\documentclass[preprint,5p,times,twocolumn]{elsarticle}
\usepackage{amsmath,amssymb}
\usepackage{graphicx}
\usepackage{hyperref}
\biboptions{sort&compress}
\journal{Physics Letters B}
\begin{document}
\begin{frontmatter}
\title{A Hidden Two-Valence-Quark Component of the Proton and the Backward $\pi^+/\pi^0$ Electroproduction Ratio}
\author{Wenliang (Bill) Li}
\ead{wl584@msstate.edu}
\affiliation{organization={Department of Physics and Astronomy, Mississippi State University},
            city={Mississippi State},
            state={Mississippi},
            postcode={39762},
            country={USA}}
\begin{abstract}
A virtual photon of long wavelength scatters from the proton as a whole, at Bjorken $x_B=1$, and one of short wavelength scatters from a single quark, with the valence strength near $x_B\approx0.3$. We propose that between these limits the photon resolves the proton into a pair of valence quarks and a third quark, and is absorbed by the pair as a unit. This adds to the single-quark distribution a component near $x_B\approx0.6$, which is power suppressed and therefore hidden at large photon virtuality $Q^2$. The struck pair carries two thirds of the valence baryon number out of the target region, and the quark that is left behind must combine with an antiquark created from the vacuum. The component therefore appears as backward ($u$-channel) exclusive meson production, in which the baryon number is transferred to the fast final-state (ejectile) baryon. In a constituent-quark toy model based on the SU(6) wave function of the proton, with no gluon dynamics, we find $\sigma(n\pi^+)/\sigma(p\pi^0)=25/32$ when the photon is absorbed by the pair that goes into the fast baryon, against $200/49$ when it is absorbed by the single quark that ends up in the meson. The ratio is thus predicted to fall as $x_B$ increases from $0.3$ toward $0.6$, by up to a factor of about five, and to return toward the one-quark value as $Q^2$ increases. The one-quark picture cross-section ratio is comparable to the ratio measured in forward production. We state the assumptions and limitations behind these numbers, of which the spin structure of the photon coupling is the most important; they are benchmarks of a toy model and not QCD predictions. Above the resonance region the backward $p\pi^0$ cross section has not yet been measured, and the ratio is offered as a prediction ahead of that measurement.
\end{abstract}
\end{frontmatter}

\section{Introduction}
\begin{figure}[t]
\centering
\includegraphics[width=0.9\columnwidth]{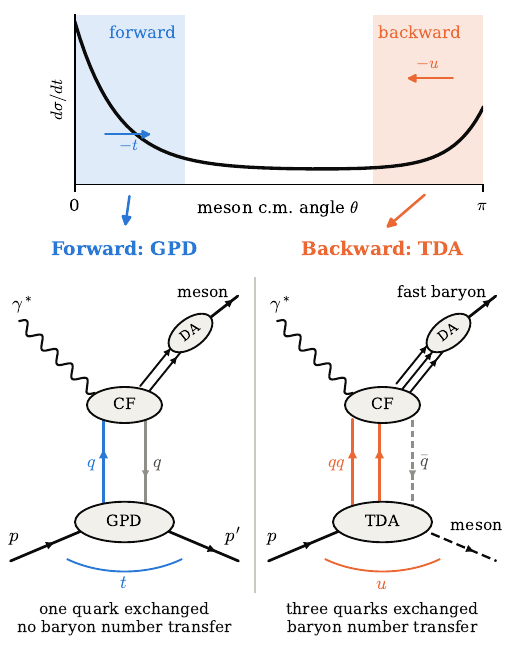}
\caption{Forward and backward exclusive meson electroproduction, $\gamma^*p\to MN$. Top: sketch of the dependence of the cross section on the c.m.\ angle of the meson, with a forward peak at small $-t$ and a backward peak at small $-u$. Bottom left: near-forward production, in which a generalized parton distribution (GPD) supplies one quark to the hard coefficient function (CF) and takes it back, so that the baryon number stays with the target. Bottom right: backward production, in which a nucleon-to-meson transition distribution amplitude (TDA) describes the exchange of three quarks and the baryon number is carried to the fast baryon, whose quarks are described by a distribution amplitude (DA). Arrows on the exchanged lines show the direction of momentum flow. The backward diagram is drawn in the domain considered in this work: two quarks leave the target, and the third momentum fraction is negative, so that an antiquark is returned and forms the meson with the remaining valence quark. The diagrams follow those of Ref.~\cite{pire2021}.}
\label{fig:mechanism}
\end{figure}

Backward-angle ($u$-channel) exclusive meson electroproduction, in which the baryon is emitted along the direction of the virtual photon and the meson is left in the target region, has been observed at Jefferson Lab for the $\pi^+$ \cite{park2018} and for the $\omega$ \cite{li2019}. In near-forward meson production, generalized parton distributions (GPDs) can enter the factorized description. Backward production instead motivates a description in terms of nucleon-to-meson transition distribution amplitudes (TDAs) together with a distribution amplitude (DA) for the final-state baryon \cite{pire2021,pire2015}; the two mechanisms are compared schematically in Fig.~\ref{fig:mechanism}. The factorized description of exclusive production with a leading baryon was proposed in Ref.~\cite{frankfurt1999}, which introduced a skewed distribution amplitude defined through a three-quark operator between the proton and the meson, the forerunner of the TDA. That work gave qualitative predictions only and did not address the relative rates of different meson channels. The existing data motivate this description but do not establish a unique underlying mechanism.

In this paper we propose a simple physical picture of the backward regime: the virtual photon is absorbed by two valence quarks of the proton acting as a unit. We argue that such a component is expected on general grounds, as the intermediate step between a long-wavelength photon, which scatters from the proton as a whole, and a short-wavelength photon, which scatters from a single quark. We then work out its consequence for one observable, the ratio of the backward $n\pi^+$ and $p\pi^0$ cross sections, in a constituent-quark toy model. Section~\ref{sec:kin} sets out the kinematics and the connection to TDAs, Sec.~\ref{sec:resolution} presents the resolution argument, Sec.~\ref{sec:toy} the toy model, its assumptions, and its prediction, Sec.~\ref{sec:limits} the limitations of the model, and Sec.~\ref{sec:tests} the tests. The $\omega$ channel, whose polarization provides a further test, the comparison with the published $p\omega$ and $n\pi^+$ cross sections, and the relation to the question of what carries the baryon number are treated in a longer paper \cite{li_long}. This study is restricted to a proton target.

\section{Kinematics and connection to TDAs}
\label{sec:kin}
For $\gamma^*(q)\,p(P)\to B(P')\,M(k)$ the photon virtuality is $Q^2=-q^2$. The invariant mass $W$ of the photon--proton system, which is also that of the final baryon--meson system, is given by $W^2=(P+q)^2$. The Bjorken variable is $x_B=Q^2/(2P\cdot q)$; in the parton picture it is the fraction of the proton momentum carried by the constituent that absorbs the photon. The squared four-momentum transfer from the photon to the meson is $t=(q-k)^2$, and that from the target proton to the meson is $u=(P-k)^2$. Backward production corresponds to $|u|$ small compared with the hard scales, with the baryon moving approximately along the virtual-photon direction in the hadronic center-of-mass frame. In the collinear factorization regime the leading transverse amplitude takes the schematic form
\begin{equation}
{\cal A}_T\sim\Phi_B\otimes H_T\otimes T^{p\to M},
\quad T^{p\to M}\sim\langle M|qqq|p\rangle,
\label{eq:fact}
\end{equation}
where $\Phi_B$ is the baryon DA and $H_T$ the hard-scattering kernel; spin, color, gauge links, and scale dependence are left implicit. The light-cone momentum fractions of the three quark operators satisfy $x_1+x_2+x_3=2\xi$, with $\xi$ the skewness. In the DGLAP-like domain, where two fractions are positive and one is negative, the TDA admits a partonic interpretation in which two quarks are emitted and one antiquark is absorbed at the nucleon-to-meson transition \cite{pire2021}. This interpretation motivates, but does not prove, the two-valence-quark hypothesis adopted below. In any given diagram the hard photon couples to a single quark, and hard gluon exchanges redistribute momentum among the three. The physical amplitude receives coherent contributions from all support domains, and the full three-quark operator is retained throughout.

\begin{figure*}[t]
\centering
\includegraphics[width=0.8\textwidth]{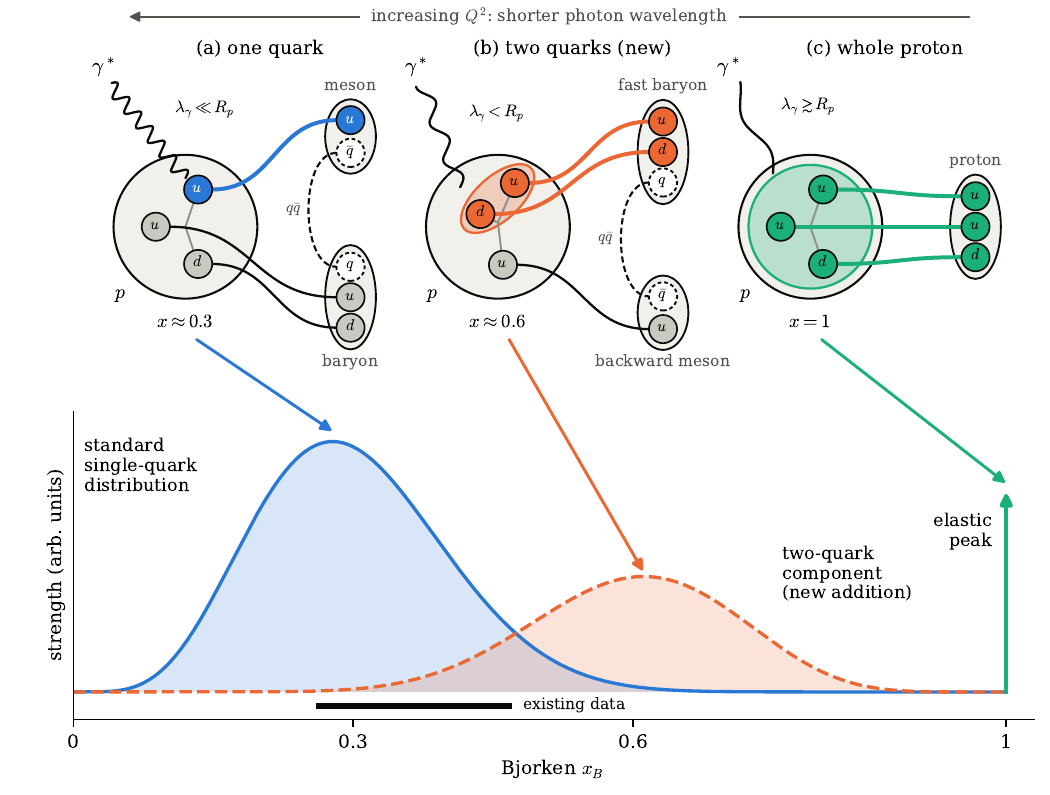}
\caption{Three stages of photon absorption by a proton made of three valence quarks, and where each appears in $x_B$. (a) The photon is absorbed by one valence quark, which populates the standard single-quark distribution peaked near $x_B\approx0.3$ (solid). (b) The photon is absorbed by two valence quarks, which are carried into the fast baryon while the third quark forms the backward meson; this adds a new component peaked near $x_B\approx0.6$ (dashed). (c) The photon is absorbed by the proton as a whole, which gives the elastic peak at $x_B=1$ (vertical arrow). Quark lines follow each valence quark into the final state; the struck quarks and their lines are shown in color, and the created $q\bar q$ pair is drawn dashed. The strength moves from (c) through (b) to (a) as $Q^2$ increases. The photon lines are drawn with a period that indicates the photon wavelength $\lambda_\gamma=2\pi/Q$ relative to the proton radius $R_p$; they are schematic and not to scale. The curves are the toy distributions described in Sec.~\ref{sec:toy}, drawn for $\alpha=6$. The relative sizes of the three contributions are not fixed by the model: the two-quark component is drawn at half the area of the one-quark one, and the height of the elastic line is arbitrary. The horizontal bar marks the $x_B$ range of the published backward $p\omega$ \cite{li2019} and $n\pi^+$ \cite{park2018} cross sections.}
\label{fig:xB}
\end{figure*}

\section{A missing step between the nucleon and a single quark}
\label{sec:resolution}
The virtuality of the photon, $Q^2$, sets its resolution: its wavelength in the plane transverse to its direction is of order $1/Q$. When this wavelength is large compared with the proton, the photon scatters from the proton as a whole, and the strength is concentrated in the elastic peak at $x_B=1$. When it is small compared with the separation between the quarks, the photon scatters from a single quark, and for three valence quarks the strength is concentrated near $x_B\approx0.3$. The usual partonic description passes directly from the first limit to the second, from one object that carries all of the momentum to three objects that each carry about a third of it. A probe whose wavelength is decreased continuously should not make this step at once. Before it resolves a single quark, it should pass through a range of wavelengths at which it resolves the proton into two parts, a pair of quarks and a third quark, and scatters from the pair as a unit. Since quasi-elastic scattering from a subsystem that carries a fraction $x$ of the proton momentum appears at $x_B\simeq x$, the three stages are located at $x_B=1$, $x_B\approx0.6$, and $x_B\approx0.3$ (Fig.~\ref{fig:xB}). For the exclusive reaction this identification is a heuristic, which is qualified in Sec.~\ref{sec:limits}. We propose that the two-quark component is this intermediate step.

The stages are not sharply separated in $Q^2$, because $x_B$ and $Q^2$ are independent kinematic variables: at any $Q^2$ all three can contribute, with weights that change with $Q^2$. Scattering that leaves a system of $n$ constituents intact is suppressed by the form factor of that system, which by dimensional counting falls as $(1/Q^2)^{n-1}$ \cite{brodsky1973}: there is no suppression for a single quark ($n=1$), a factor $1/Q^2$ for a quark pair ($n=2$), and a factor $1/Q^4$ for the whole proton ($n=3$). Since a cross section is proportional to the square of the form factor, the two-quark contribution is expected to fall roughly as $1/Q^4$ relative to scattering from a single quark, and the elastic contribution as $1/Q^8$. As $Q^2$ increases, the strength therefore moves from $x_B=1$ through the two-quark region to the single-quark region, and the two-quark component fades more slowly than the elastic peak. In this sense it bridges the two limits. It is a power-suppressed contribution, so that its absence from parton distributions extracted at large $Q^2$ is expected and is not in conflict with the proposal.

The range of $Q^2$ in which the transition takes place can be estimated from the size of the proton, although only roughly, because the resolution of the photon is $1/Q$ up to a numerical factor that depends on the measure adopted. Taking the full wavelength, $2\pi/Q$, the photon is $1.2$~fm at $Q^2=1$~GeV$^2$ and $0.7$~fm at $Q^2=3$~GeV$^2$, and it matches the proton charge radius of $0.84$~fm at $Q^2\approx2.2$~GeV$^2$. The same range is indicated by data. By $Q^2\approx1$~GeV$^2$ the elastic form factors have fallen to less than a fifth of their values at $Q^2=0$, and between about $1$ and $3$~GeV$^2$ inclusive scattering passes from resonance-dominated to scaling behavior, as discussed below. We therefore take $Q^2\approx1$--$3$~GeV$^2$ as the range in which the photon passes from seeing the proton as a whole to resolving its parts, and it is where we expect the two-quark component to be most visible. It is also the range of the existing backward data. By the counting rules above, the two-quark strength relative to the single-quark strength falls by about an order of magnitude across this range, and the elastic strength by about two orders. The picture therefore predicts a $Q^2$ dependence at fixed $x_B$ as well as an $x_B$ dependence: as $Q^2$ increases, the cross-section ratio of Sec.~\ref{sec:toy} should move from its two-quark value toward its one-quark value.

The same sequence is well established in nuclei. In inclusive electron scattering from a nucleus with $A$ nucleons, the elastic peak lies at $x_B=A$ and quasi-elastic scattering from single nucleons at $x_B\approx1$, and the region $1<x_B<2$ between them is dominated by scattering from correlated two-nucleon pairs \cite{egiyan2006,fomin2012}. The two-quark component proposed here is the analog of these pairs inside the nucleon. The important difference is confinement: a struck quark pair cannot be knocked out as such and must hadronize. Channels in which the pair reappears in a fast baryon, as in backward meson production, are therefore the natural place to look for it.

A further feature sets the two-quark stage apart from the other two. In elastic scattering the baryon number stays with the recoiling proton, and in single-quark scattering most of it stays with the two spectator quarks in the target region. When the photon is absorbed by two quarks, the struck pair carries, in the valence-quark bookkeeping, two thirds of the baryon number of the proton away from the target region. What is left behind is a single valence quark, which carries color and cannot remain on its own. The reaction can be completed only by a quark--antiquark pair drawn from the QCD vacuum: the antiquark combines with the left-behind quark, so that the target remnant is a meson and not a baryon, and the quark joins the struck pair to complete the fast baryon [Fig.~\ref{fig:xB}(b)]. Two-quark absorption is therefore necessarily accompanied by the transfer of baryon number out of the target region and by the creation of a pair from the vacuum. This is why the mechanism appears as backward meson production. It is also why the rates of the different channels depend on the flavor of the created pair, $d\bar d$ for $n\pi^+$ and $u\bar u$ or $d\bar d$ for $p\pi^0$. Whether the baryon number is in fact carried by the valence quarks, or by a gluonic junction that travels with them, is a separate question that this picture does not settle; we return to it in Sec.~\ref{sec:limits}.

The flavor flows that follow from this are listed in Table~\ref{tab:flavor}. Writing the struck pair as $qq$, the left-behind quark as $q_s$, and the created pair as $f\bar f$, the reaction is
\begin{equation}
uud\longrightarrow (qqf)_B+(q_s\bar f)_M ,
\label{eq:flow}
\end{equation}
where $B$ and $M$ denote the fast baryon and the meson. With the valence quarks labeled $u_1u_2d$ there are three ways to select the pair, one $uu$ and two $ud$, and each can be completed by a $u\bar u$ or a $d\bar d$ pair. A struck $ud$ pair leaves a $u$ quark behind; it leads to $p\pi^0$ or $p\omega$ with a created $u\bar u$ pair and to $n\pi^+$ with a created $d\bar d$ pair. The struck $uu$ pair leaves the $d$ quark behind; it leads to $p\pi^0$ or $p\omega$ with a created $d\bar d$ pair and to $\Delta^{++}\pi^-$ with a created $u\bar u$ pair, because on a proton target a $\pi^-$ cannot accompany a nucleon. The counts in the table are numbers of valence labels and not amplitudes. The amplitudes for the two pion channels are constructed in Sec.~\ref{sec:toy}.

\begin{table}[b]
\caption{Minimal proton-target flavor flows. Multiplicities count valence labels, not independent quantum amplitudes.}
\label{tab:flavor}
\centering
\begin{tabular*}{\columnwidth}{@{\extracolsep{\fill}}ccccc}
\hline
\rule{0pt}{2.6ex}Pair & $q_s$ & $f$ & Final state & Count\\[0.3ex]
\hline
\rule{0pt}{2.6ex}$uu$ & $d$ & $d$ & $p\pi^0,p\omega$ & 1\\
$ud$ & $u$ & $u$ & $p\pi^0,p\omega$ & 2\\
$ud$ & $u$ & $d$ & $n\pi^+$ & 2\\
$uu$ & $d$ & $u$ & $\Delta^{++}\pi^-$ & 1\\
\hline
\end{tabular*}
\end{table}

In inclusive scattering at moderate $Q^2$ the region between the elastic peak and the scaling region is occupied by the nucleon resonances; for $Q^2=1$--$2$~GeV$^2$, $x_B=2/3$ corresponds to $W=(M^2+Q^2/2)^{1/2}\approx1.2$--$1.4$~GeV. On average the resonance strength follows the scaling curve, a regularity known as quark-hadron duality \cite{bloom1970,melnitchouk2005}. The two-quark component is not an alternative to this description. It is a partonic reading of part of the strength in this region, and we do not attempt to derive the resonance spectrum from it. Scattering from diquarks as a power-suppressed contribution to inclusive scattering was considered long ago \cite{abbott1979,fredriksson1982,anselmino1993}. What is added here is the proposal that backward exclusive production selects this component, together with the prediction of Sec.~\ref{sec:toy} for the flavor of the backward meson.

If the two-quark component is taken seriously, the valence structure of the nucleon is described not only by the single-quark distributions $u(x)$ and $d(x)$ but also by distributions of quark pairs. The proton has three valence pairs, two $ud$ pairs and one $uu$ pair, with distributions $D^p_{ud}(x)$ and $D^p_{uu}(x)$ in the fraction $x$ carried by the pair, normalized to $2$ and $1$. The neutron has $D^n_{ud}(x)$ and $D^n_{dd}(x)$, with $D^n_{ud}=D^p_{ud}$ and $D^n_{dd}=D^p_{uu}$ by isospin symmetry. In SU(6) a $ud$ pair has spin 0 with probability $3/4$ and spin 1 with probability $1/4$, whereas a $uu$ or $dd$ pair always has spin 1 [Eq.~(\ref{eq:su6})]. These distributions are introduced here at the level of the toy model only. Their operator definition, their scale dependence, and their relation to the TDAs and to the double parton distributions used for multiparton interactions are open questions.

\section{Constituent-quark toy model}
\label{sec:toy}
The consequence of the two-quark hypothesis for a measurable quantity can be worked out, without introducing any gluon dynamics, from the SU(6) spin-flavor wave function of the proton. We consider the ratio of the backward $n\pi^+$ and $p\pi^0$ cross sections, $R_+\equiv\sigma(n\pi^+)/\sigma(p\pi^0)$, at the same kinematics. We compare two limiting pictures of backward production. In both, one valence quark of the proton ends up in the meson, and the other two, together with a created quark, form the fast baryon. We call the first the meson quark and the other two the baryon pair. The two pictures differ in which of these absorbs the photon. In the one-quark picture the photon is absorbed by the meson quark; this is the quark flow of Fig.~\ref{fig:xB}(a). In the two-quark picture it is absorbed by the baryon pair, Fig.~\ref{fig:xB}(b), and the meson quark is then the quark that is left behind. The one-quark picture serves as a reference, and its value is compared with forward data in Sec.~\ref{sec:forward}. It specifies which quark the photon couples to, but it does not explain how the baryon comes to be the fast hadron, whereas in the two-quark picture the pair that absorbs the photon is the one that is carried forward.

\subsection{Assumptions}
\label{sec:assume}
The model rests on the following assumptions.
\begin{enumerate}
\item[(i)] The proton is described by the SU(6) spin-flavor wave function of three constituent quarks. No gluon dynamics is included.
\item[(ii)] One valence quark ends up in the meson and the other two in the fast baryon. The photon is absorbed either by the meson quark (one-quark picture) or by the baryon pair (two-quark picture).
\item[(iii)] The photon couples to the charge of the quark or quarks that absorb it.
\item[(iv)] The quark--antiquark pair that completes the two hadrons is created with vacuum quantum numbers, $^3P_0$, as in the quark-pair-creation model of hadronic decays \cite{micu1969,leyaouanc1973}. It is therefore in a spin triplet, and $u\bar u$ and $d\bar d$ pairs are created with equal amplitude.
\item[(v)] The meson is emitted collinearly. The two channels are compared at the same kinematics, and the mass differences between the two pions and between the two nucleons are neglected.
\item[(vi)] The Bjorken variable $x_B$ is identified with the fraction of the proton momentum carried by the quark or quarks that absorb the photon.
\end{enumerate}
What follows from these assumptions is worked out in the remainder of this section. What changes when they are relaxed is the subject of Sec.~\ref{sec:limits}.

\subsection{Momentum-fraction reach}
\label{sec:reach}
If the photon is absorbed quasi-elastically by a subsystem that carries a light-cone fraction $x$ of the proton momentum, then $x_B\simeq x$ up to mass and transverse-momentum corrections. Absorption by a single valence quark, Fig.~\ref{fig:xB}(a), is the mechanism behind the standard parton distribution, whose valence strength is concentrated near $x_B\approx0.3$. Absorption by two valence quarks, Fig.~\ref{fig:xB}(b), involves a subsystem that carries about twice that fraction, and it therefore adds to the distribution a new component near $x_B\approx0.6$.

As an illustration, let the three valence quarks share the proton momentum with the symmetric weight $\prod_i x_i^{\alpha-1}\,\delta(1-x_1-x_2-x_3)$. The fraction carried by one quark then follows a beta distribution ${\rm B}(\alpha,2\alpha)$ with mean $1/3$, and the fraction carried by a pair, $x_1+x_2=1-x_3$, follows its mirror image ${\rm B}(2\alpha,\alpha)$ with mean $2/3$. The parameter $\alpha$ sets only the width. Momentum carried by gluons and sea quarks lowers both means; Fig.~\ref{fig:xB} is drawn with $10\%$ of the momentum outside the valence quarks, for which the means are $0.30$ and $0.60$. The size of the two-quark component relative to the single-quark distribution is not determined by the model. Figure~\ref{fig:xB} illustrates this hypothesis and is not a prediction for the $x_B$ dependence of any cross section.

\subsection{Quark--pair content of the proton}
With one quark singled out, the SU(6) proton wave function reads
\begin{align}
|p^\uparrow\rangle=\frac{1}{\sqrt{18}}\Big[&3\,u^\uparrow(ud)_{0,0}+u^\uparrow(ud)_{1,0}-\sqrt2\,u^\downarrow(ud)_{1,1}\nonumber\\
&-\sqrt2\,d^\uparrow(uu)_{1,0}+2\,d^\downarrow(uu)_{1,1}\Big],
\label{eq:su6}
\end{align}
where $(qq')_{S,S_z}$ denotes a pair with spin $S$ and projection $S_z$. The spin-0 pair is antisymmetric in both flavor and spin, $(ud)_{0,0}=\tfrac12(ud-du)(\uparrow\downarrow-\downarrow\uparrow)$, and the spin-1 pairs are symmetric in both, for example $(ud)_{1,0}=\tfrac12(ud+du)(\uparrow\downarrow+\downarrow\uparrow)$ and $(uu)_{1,1}=uu\,\uparrow\uparrow$. With this convention the relative signs in Eq.~(\ref{eq:su6}) are fixed by the requirement that the state be symmetric under the exchange of any two quarks. The single quark is a $u$ accompanied by a $ud$ pair with probability $2/3$ (of which $1/2$ is spin-0 and $1/6$ spin-1), and a $d$ accompanied by a spin-1 $uu$ pair with probability $1/3$.

\subsection{The \texorpdfstring{$n\pi^+/p\pi^0$}{n pi+ / p pi0} ratio}
The amplitudes are obtained in three steps.

\textit{Spin of the meson quark.} The pion is formed from the meson quark $q$ and the antiquark of the pair $q_v\bar q_v$ created from the vacuum, with their spins coupled to zero,
\begin{equation}
|\pi\rangle_{\rm spin}=\frac{1}{\sqrt2}\left(q^\uparrow\bar q_v^\downarrow-q^\downarrow\bar q_v^\uparrow\right).
\label{eq:pispin}
\end{equation}
We assume that the pair is created with vacuum quantum numbers ($^3P_0$), as in the quark-pair-creation model of hadronic decays \cite{micu1969,leyaouanc1973}. Its spins are then coupled to one, and for emission along the collinear axis only the component with zero projection, $(q_v^\uparrow\bar q_v^\downarrow+q_v^\downarrow\bar q_v^\uparrow)/\sqrt2$, contributes. Projecting the meson quark and the antiquark onto Eq.~(\ref{eq:pispin}) gives the amplitude $+1/2$ if the meson quark has spin up and $-1/2$ if it has spin down; the sign is that of the corresponding term in Eq.~(\ref{eq:pispin}). In both cases the created quark $q_v$, which takes the place of the meson quark in the baryon, has the same spin projection as the quark it replaces. Pion emission therefore leaves the spin of the quark line unchanged and multiplies the amplitude by the sign of the spin of the meson quark. In operator form this is $\sigma_z^{(i)}/2$ acting on the meson quark $i$, the pion coupling of the nonrelativistic quark model.

\textit{Flavor of the meson quark.} A $u$ meson quark forms a $\pi^+=u\bar d$ with a created $d\bar d$ pair. The created $d$ replaces it in the baryon, which becomes a neutron. A $d$ meson quark cannot form a $\pi^+$. Either flavor can form a $\pi^0$ with a created pair of its own flavor, and the baryon remains a proton. Since $\pi^0=(u\bar u-d\bar d)/\sqrt2$, the overlap is $+1/\sqrt2$ for a $u$ and $-1/\sqrt2$ for a $d$ meson quark. We assume that the QCD vacuum has no preference for either flavor, so that $u\bar u$ and $d\bar d$ pairs are created with equal amplitude, as isospin symmetry requires.

\textit{Sum over quarks.} Each term is weighted by a photon factor, $w_u$ or $w_d$ according to whether the meson quark is a $u$ or a $d$; the two sets of weights are specified below. Any of the three valence quarks can be the meson quark, and their amplitudes add. For $p\pi^0$ the baryon returns to the initial proton state, so the amplitude is a sum over the quarks of the proton in which a $u$ quark contributes $\pm w_u/\sqrt2$ and a $d$ quark $\mp w_d/\sqrt2$, with the upper sign for spin up and the lower sign for spin down. If $N_{q\uparrow}$ and $N_{q\downarrow}$ denote the mean numbers of quarks of flavor $q$ with spin along and against the spin of the proton, the sum is
\begin{align}
{\cal A}(p\pi^0)&\propto\frac{1}{\sqrt2}\left[(N_{u\uparrow}-N_{u\downarrow})\,w_u-(N_{d\uparrow}-N_{d\downarrow})\,w_d\right]\nonumber\\
&=\frac{1}{\sqrt2}\left(\Delta u\,w_u-\Delta d\,w_d\right),
\label{eq:Api0}
\end{align}
where $\Delta q\equiv N_{q\uparrow}-N_{q\downarrow}$ is the net number of quarks of flavor $q$ aligned with the proton spin. Quarks of the same flavor and opposite spin cancel in the sum, so that the amplitude depends on the net alignment and not on the quark numbers $2$ and $1$. The values of $\Delta u$ and $\Delta d$ follow from Eq.~(\ref{eq:su6}). The single quark is $u^\uparrow$, $u^\downarrow$, $d^\uparrow$, or $d^\downarrow$ with probability $5/9$, $1/9$, $1/9$, or $2/9$, and because the wave function is symmetric the same holds for each of the three quarks. Hence $N_{u\uparrow}=5/3$, $N_{u\downarrow}=1/3$, $N_{d\uparrow}=1/3$, and $N_{d\downarrow}=2/3$, and
\begin{equation}
\Delta u=\frac43,\qquad\Delta d=-\frac13 .
\label{eq:deltas}
\end{equation}
For $n\pi^+$ only the $u$ quarks contribute, and each carries the weight $w_u$. The remaining factor is the matrix element between the proton and the neutron of the operator that turns a $u$ quark into a $d$ quark and multiplies by the sign of its spin, $\sum_i\sigma_z^{(i)}\tau_-^{(i)}$. Isospin symmetry relates it to the proton expectation value of $\sum_i\sigma_z^{(i)}\tau_3^{(i)}$, which is $\Delta u-\Delta d=5/3$, so that
\begin{equation}
{\cal A}(n\pi^+)\propto(\Delta u-\Delta d)\,w_u ,
\label{eq:Apip}
\end{equation}
with the same constant of proportionality as in Eq.~(\ref{eq:Api0}). The cross section of each channel is proportional to the square of its amplitude. In the toy model the constant of proportionality is the same for the two channels, because they are compared at the same kinematics and the mass differences between the two pions and between the two nucleons are neglected. The ratio of cross sections is therefore the ratio of the squared amplitudes,
\begin{align}
R_+\equiv\frac{\sigma(n\pi^+)}{\sigma(p\pi^0)}
&=\frac{|{\cal A}(n\pi^+)|^2}{|{\cal A}(p\pi^0)|^2}\nonumber\\
&=\frac{2(\Delta u-\Delta d)^2w_u^2}{(\Delta u\,w_u-\Delta d\,w_d)^2}
=\frac{50\,w_u^2}{(4w_u+w_d)^2}.
\label{eq:Rtoy}
\end{align}
The factor of $2$ comes from the $1/\sqrt2$ in ${\cal A}(p\pi^0)$, and the last form follows on inserting the values of Eq.~(\ref{eq:deltas}).
For a flavor-blind probe, $w_u=w_d$, Eq.~(\ref{eq:Rtoy}) gives $R_+=2$, the isospin Clebsch--Gordan value for $p\to N\pi$.

In the one-quark picture the photon is absorbed by the meson quark, and the weights are the charges of that quark, $w_u=e_u=2/3$ and $w_d=e_d=-1/3$. In the two-quark picture the photon is absorbed by the baryon pair, and the weights are the charges of that pair: $w_u=e_u+e_d=1/3$ when the meson quark is a $u$ and the pair is $ud$, and $w_d=2e_u=4/3$ when the meson quark is the $d$ and the pair is $uu$. The results are collected in Table~\ref{tab:toy}:
\begin{equation}
R_+^{(1q)}=\frac{200}{49}\approx4.1,\qquad
R_+^{(2q)}=\frac{25}{32}\approx0.78 .
\label{eq:Rtoyvalues}
\end{equation}
The two pictures differ by a factor of about five. The origin is simple. A $\pi^+$ can only accompany the $ud$ pair, of charge $1/3$, whereas a $\pi^0$ can also accompany the $uu$ pair, of charge $4/3$; in addition, because $\Delta d<0$, the two terms in ${\cal A}(p\pi^0)$ add constructively when $w_u$ and $w_d$ have the same sign, as for the pair charges, and destructively when they have opposite signs, as for the single-quark charges. Two-quark exchange therefore enhances $p\pi^0$ relative to $n\pi^+$.

\begin{table}[b]
\caption{Toy-model ratio $R_+=\sigma(n\pi^+)/\sigma(p\pi^0)$ for three choices of the photon weights $w_u$ and $w_d$. The spin-triplet column, from Eq.~(\ref{eq:Rtoy}), is the case adopted in this work; the spin-singlet column, from Eq.~(\ref{eq:Rsinglet}) of Sec.~\ref{sec:limits}, is shown for comparison.}
\label{tab:toy}
\centering
\begin{tabular*}{\columnwidth}{@{\extracolsep{\fill}}lcccc}
\hline
\rule{0pt}{2.6ex} & & & \multicolumn{2}{c}{$R_+$}\\
Coupling & $w_u$ & $w_d$ & Triplet & Singlet\\[0.3ex]
\hline
\rule{0pt}{2.6ex}%
Flavor-blind & $1$ & $1$ & $2$ & $2$\\
One quark & $2/3$ & $-1/3$ & $200/49\approx4.1$ & $8/25=0.32$\\
Two quarks & $1/3$ & $4/3$ & $25/32\approx0.78$ & $1/2$\\
\hline
\end{tabular*}
\end{table}

Combined with the momentum-fraction argument of Fig.~\ref{fig:xB}, the model implies a trend rather than a single number. If one-quark absorption dominates near $x_B\approx0.3$ and two-quark absorption near $x_B\approx0.6$, then $R_+$ should fall as $x_B$ increases, from about four toward a value below one. By the counting argument of Sec.~\ref{sec:resolution}, at fixed $x_B$ it should move back toward the one-quark value as $Q^2$ increases.

\subsection{Comparison of the one-quark value with forward meson electroproduction data}
\label{sec:forward}
The one-quark picture cross-section ratio can be checked against existing data, because absorption of the photon by the quark that ends up in the meson is the quark flow of forward production. Near-forward cross sections for the two pion channels have been measured at almost the same kinematics, at $x_B\approx0.37$. For $n\pi^+$, the cross sections $\sigma_T$ and $\sigma_L$ for transverse and longitudinal photons were separated at $Q^2=2.41$~GeV$^2$, $W=2.22$~GeV, and $-t=0.245$~GeV$^2$ \cite{blok2008}. For $p\pi^0$, the combination $\sigma_T+\epsilon\sigma_L$ was measured at $Q^2=2.35$~GeV$^2$ and $W=2.22$~GeV, with a virtual-photon polarization $\epsilon=0.65$ \cite{fuchey2011}. Forming the same combination for $n\pi^+$ and interpolating the $p\pi^0$ data to the same $-t$, we obtain $R_+=4.7\pm0.4$. The $p\pi^0$ cross section was later found to be compatible with a purely transverse one at $Q^2=1.5$--$2.0$~GeV$^2$ \cite{defurne2016}; if this is assumed here as well, the ratio of the transverse cross sections is $R_+=3.2\pm0.2$. The one-quark picture cross-section ratio of $200/49\approx4.1$ lies between the two. Over the range $-t=0.20$--$0.37$~GeV$^2$ covered by both measurements, the first ratio varies from $6.0$ to $4.1$ and the second from $3.7$ to $3.1$, although away from $-t=0.245$~GeV$^2$ the two data sets are less well matched in $Q^2$ and $W$. The reference value thus has the right size in the regime for which it is intended. The comparison is not a precise test, because the two channels differ in their composition: the $n\pi^+$ cross section has a large longitudinal part and the $p\pi^0$ cross section little or none, whereas the toy model assigns the same charge coupling to both.

\section{Limitations of the model}
\label{sec:limits}
The results of Sec.~\ref{sec:toy} are benchmarks of a toy model and not QCD predictions. This section collects the shortcomings of the model. Most of them follow directly from the assumptions of Sec.~\ref{sec:assume}.

\textit{Spin state of the created pair.} The values of $R_+$ depend on assumption (iv). If the pair were created in a spin singlet, the pion would be emitted through a spin-independent operator, and the quark numbers $2$ and $1$ would replace $\Delta u$ and $\Delta d$ in Eqs.~(\ref{eq:Api0}) and (\ref{eq:Apip}), so that \begin{equation}
R_+^{\rm singlet}=\frac{2\,w_u^2}{(2w_u-w_d)^2}.
\label{eq:Rsinglet}
\end{equation}
This gives $8/25$ in the one-quark picture and $1/2$ in the two-quark picture (Table~\ref{tab:toy}). The ratio would then be below unity in both pictures, and it would rise with $x_B$ instead of falling. The trend of Sec.~\ref{sec:toy} therefore rests on the pair being created in a spin triplet. There are two reasons to adopt this assumption. First, a quark--antiquark pair with orbital angular momentum $L$ and spin $S$ has parity $(-1)^{L+1}$ and charge conjugation $(-1)^{L+S}$, so that the quantum numbers of the vacuum, $0^{++}$, require $L=1$ and $S=1$; a spin-singlet pair cannot carry them. A pair that originates from a gluon is likewise a spin triplet. Second, the result does not depend on which component of the triplet contributes. By rotational invariance the spin-flip operators $\sigma_\pm^{(i)}$ give the same ratio as $\sigma_z^{(i)}$, so that Eq.~(\ref{eq:Rtoy}) holds for any spin-triplet pair and not only for the collinear $^3P_0$ component used in Sec.~\ref{sec:toy}. A measurement of $R_+$ thus tests the spin state of the created pair together with the two-quark picture.

\textit{Photon coupling.} The values also depend on assumption (iii), that the photon couples to a charge. If the photon instead couples through a spin-flip operator, $\sum_je_j\sigma_\pm^{(j)}$, the one-quark value of $R_+$ is unchanged, $200/49$, but in the two-quark picture the $p\pi^0$ amplitude cancels while the $n\pi^+$ amplitude does not, so that $R_+$ would rise with $x_B$ instead of falling. The values of Table~\ref{tab:toy} are therefore a prediction for the charge coupling only. Since the backward cross section is expected to be transverse dominated \cite{pire2021}, the spin dependence of the photon coupling is the principal uncertainty of the toy model, and the model does not determine which coupling applies.

\textit{Path between the one-quark and two-quark limits.} The model fixes $R_+$ only in two limits. The first is pure one-quark absorption, for which $R_+=200/49\approx4.1$ and which is expected to dominate near $x_B\approx0.3$. The second is pure two-quark absorption, for which $R_+=25/32\approx0.78$ and which is expected to dominate near $x_B\approx0.6$. The model does not fix the path between them. If the two mechanisms contribute to the same final states with amplitudes of relative weight $a$ for one-quark and $b$ for two-quark absorption, the photon weights are $w_u=(2a+b)/3$ and $w_d=(-a+4b)/3$, and Eq.~(\ref{eq:Rtoy}) becomes
\begin{equation}
R_+=\frac{50\,|2a+b|^2}{|7a+8b|^2}.
\label{eq:Rmix}
\end{equation}
The one-quark limit is $b=0$ and the two-quark limit is $a=0$. If $a$ and $b$ have the same sign, or if the two mechanisms add incoherently, $R_+$ moves monotonically from $200/49$ to $25/32$ as $b/a$ grows. A relative phase changes this: $R_+$ can then leave the interval between the two limits, and it vanishes for $b=-2a$. The fall of $R_+$ with $x_B$ is therefore the expectation in the simplest case only. Its actual form depends on the relative size and phase of the two contributions, which the model does not determine.

\textit{Identification of $x_B$.} Two qualifications apply to assumption (vi), the identification of $x_B$ with the momentum fraction of the pair. First, the relation $x_B\simeq x$ is that of inclusive quasi-elastic scattering. In the exclusive backward reaction, conservation of light-cone momentum gives a different statement: the meson retains the fraction $1-x_B$ of the proton momentum, and $x_B$ is the fraction transferred to the fast baryon. In the TDA description this is the sum of the three quark fractions, $x_1+x_2+x_3=2\xi$ with $\xi\simeq x_B/(2-x_B)$, expressed in units of the average of the proton and meson momenta \cite{pire2021}. If the pair carries the fraction $x$ and the created antiquark brings the fraction $y$ into the meson, then $x_B=x-y$. The identification $x_B\simeq x$ therefore assumes that the created pair is soft, $y\ll x$, and it is used here as a heuristic; for a given pair fraction the strength appears at $x_B\le x$. Second, target-mass corrections are not small at the values of $Q^2$ considered here. A light-cone fraction $x$ corresponds to $x_B=x/(1-x^2M^2/Q^2)$, where $M$ is the proton mass, so that $x=0.6$ appears at $x_B=0.67$ for $Q^2=3$~GeV$^2$ and at $x_B=0.71$ for $Q^2=2$~GeV$^2$, whereas $x=0.3$ is shifted by about $0.01$. The two effects act in opposite directions. The positions $x_B\approx0.3$ and $0.6$ quoted throughout are therefore indicative.

\textit{Nucleon resonances.} The proposed test is complicated by the nucleon resonances. At $x_B=0.6$ the invariant mass is $W=1.24$, $1.65$, $1.84$, and $2.05$~GeV for $Q^2=1$, $2.75$, $3.75$, and $5$~GeV$^2$, so that $W>2$~GeV requires $Q^2\gtrsim4.7$~GeV$^2$. In the range $Q^2\approx1$--$3$~GeV$^2$, where the two-quark component is expected to be most visible, $x_B\approx0.6$ therefore lies in the resonance region. There the ratio is shaped by the individual resonances, and a value below unity would not by itself be evidence for two-quark absorption. This is a limitation of the proposed test. It can be addressed by measuring at $W$ above the resonances, at the price of a larger $Q^2$ and hence of a smaller two-quark contribution, or by averaging the ratio over the resonance region, in the spirit of the duality discussed in Sec.~\ref{sec:resolution}.

\textit{What the ratio tests.} For a charge coupling the amplitude is linear in the quark charges, and because the charges of the three valence quarks add up to one, the two-quark weights are $w_q=1-e_q$: the two-quark amplitude is the flavor-blind amplitude minus the one-quark amplitude. The same weights are obtained if the photon is absorbed by either one of the two quarks that go into the fast baryon and the two contributions are added coherently. The ratio $R_+$ therefore distinguishes absorption by the quarks that end up in the baryon from absorption by the quark that ends up in the meson. It does not test whether the pair absorbs the photon as a unit. In the leading-order TDA description the photon is likewise absorbed by a quark that ends up in the fast baryon \cite{pire2021}, so that a value of $R_+$ well below the one-quark value would not single out the mechanism proposed here. For the couplings assumed here, a measured $R_+$ near or above the flavor-blind value of $2$ at $x_B\approx0.6$ would rule out two-quark absorption as the dominant mechanism there, whereas a value below unity would be consistent with it but would not show that the pair acts as a unit. What is specific to the present proposal is the location of the strength in $x_B$ and its dependence on $Q^2$ (Sec.~\ref{sec:resolution}), together with the variation of $R_+$ with both.

\textit{Carrier of the baryon number.} The picture does not settle how the baryon number itself is carried. The bookkeeping used here assigns one third of the baryon number to each valence quark, which is the convention of the quark model and not a result. An alternative with a long history associates the baryon number with the gluonic junction at which the three color flux tubes of a baryon meet \cite{artru1975,rossi1977,kharzeev1996}, and recent measurements in heavy-ion collisions have been interpreted in its favor \cite{star2026}, a conclusion that calls for independent confirmation \cite{li2026}. In an exclusive two-body reaction the final baryon carries the whole baryon number by construction, whether that number resides on the quarks or on a junction, so that the flow of quarks and the flow of baryon number cannot be separated \cite{frenklakh2024}. The ratio $R_+$ therefore tests which valence quarks accompany the baryon number into the fast baryon. It does not test what carries it.

\section{Tests and outlook}
\label{sec:tests}
The two-quark picture leads to one quantitative statement that can be tested with a single pair of channels. Under the assumptions of Sec.~\ref{sec:assume}, $R_+$ differs by a factor of about five between the one-quark and two-quark limits, and it is below unity only in the latter. Backward $\pi^0$ electroproduction has been measured in the resonance region, at $Q^2=1.0$~GeV$^2$ and $W$ up to $2.0$~GeV \cite{laveissiere2004}. Above the resonance region no backward $p\pi^0$ cross section has been published; the dedicated Hall C experiment E12-20-007 \cite{e1220007} is designed to measure it. The published backward $n\pi^+$ \cite{park2018} and $p\omega$ \cite{li2019} cross sections cover $x_B\approx0.26$--$0.47$ and do not reach $x_B\approx0.6$. Two measurements would therefore test the picture: the $p\pi^0$ cross section relative to the $n\pi^+$ one at matched kinematics, and the dependence of their ratio on $x_B$ at fixed $Q^2$ and $u$, extended toward $x_B\approx0.6$. The dependence on $Q^2$ at fixed $x_B$ provides a third.

Agreement with a single ratio cannot establish the interpretation, for the reasons given in Sec.~\ref{sec:limits}. Of the open questions listed there, the spin structure of the photon coupling to the quark pair is the most pressing theoretical one. The relation of the picture to a full TDA calculation also remains to be worked out.

More broadly, the two-quark component would fill the gap between the elastic limit, in which the photon sees the nucleon as a whole, and the single-parton limit. Establishing whether the pair distributions of Sec.~\ref{sec:resolution} can be defined rigorously, and how they evolve with $Q^2$, is a task for theory; establishing whether the component exists is a task for experiment.

\section*{Acknowledgments}
I thank my wife for the discussion over breakfast that helped shape this work, and for her unconditional support and love over all these years. This work was supported by startup funds provided by the Department of Physics and Astronomy at Mississippi State University.

\section*{Declaration of competing interest}
The author declares no known competing financial interests or personal relationships that could have appeared to influence the work reported in this paper.

\section*{Data availability}
No new data were generated for the research described in the article. The published data used in Sec.~\ref{sec:forward} are available in the cited references.

\section*{Declaration of generative AI and AI-assisted technologies in the manuscript preparation process}
During the preparation of this work the author used Claude (Anthropic) and ChatGPT (OpenAI) to draft and edit text, to check the calculations, to prepare the figures, to fact-check the scientific argument, and to emulate reviewers' comments in order to improve the quality and readability of the paper. After using these tools, the author carefully reviewed and edited the content as needed and takes full responsibility for the content, factual correctness, and scientific merit of the published article.

\end{document}